\documentclass[a4paper, prb, 11pt,superscriptaddress,floatfix,nofootinbib,notitlepage,longbibliography]{revtex4-1}

\usepackage{titlesec}
\usepackage[utf8]{inputenc}
\usepackage{graphicx}
\usepackage{amsmath}
\usepackage{amssymb}
\usepackage{mathtools}
\usepackage{soul}
\usepackage{gensymb}
\usepackage{amsfonts,amssymb,amsbsy}
\usepackage{siunitx}
\usepackage{float}
\usepackage{physics}
\usepackage{booktabs}
\usepackage[percent]{overpic}

\usepackage{xcolor}
\usepackage{natbib}

\definecolor{yscol}{rgb}{0,0.5,0.375}
\usepackage{lineno}
\titleformat{\section}
  {\normalfont\Large\bfseries\raggedright}
  {}{0em}{}
\titleformat{\subsection}
  {\normalfont\large\bfseries\raggedright}
  {}{0em}{}
\usepackage{fancyhdr}
\usepackage[a4paper, bottom=2.5cm, footskip=1.5cm]{geometry}

\usepackage{xr-hyper}
\usepackage[colorlinks=true, linkcolor=blue, citecolor=blue, urlcolor=blue]{hyperref}
\def\doibase{https://doi.org/\romannumeral-`0}
\makeatletter\providecommand\href@noop[0]{\@secondoftwo}\makeatother % fix: apsrev4-1 bbl + hyperref (not in the group's main.tex)
\begin{document}

\title{Spatially Resolved Electroluminescence of Localized Excitonic States in a MoSe$_2$/WSe$_2$  Moir\'{e} Heterostructure}

\author{
    Thinh N. Tran,$^{1,\dagger,*}$
    Atif Ghafoor,$^{1,\dagger}$
    Yitao Sun,$^{2}$
    Anouar Moustaj,$^{2}$
    Takashi Taniguchi,$^{3}$
    Kenji Watanabe,$^{3}$
    Jose L. Lado,$^{2}$ and
    Shawulienu Kezilebieke$^{1,4,*}$\\[6pt]
     $^{1}$\textit{Department of Physics, Nanoscience Center, 
University of Jyväskyl\"a, FI-40014 University of Jyväskyl\"a, Finland}\\[6pt]
     $^{2}$\textit{Department of Applied Physics, Aalto University, 02150 Espoo, Finland}\\[6pt]
     $^{3}$\textit{Research Center for Materials Nanoarchitectonics, National Institute for Materials Science, Tsukuba, Japan}\\[6pt]
     $^{4}$\textit{Department of Chemistry, Nanoscience Center, 
University of Jyväskyl\"a, FI-40014 University of Jyväskyl\"a, Finland}\\[6pt]
     $^{\dagger}$These authors contributed equally\\
     $^{*}$Corresponding authors: thinh.n.tran@jyu.fi and kezilebieke.a.shawulienu@jyu.fi
}

\begin{abstract}
Moiré superlattices in twisted two-dimensional semiconductors provide a platform for engineering excitonic states through spatially modulated potentials. However, the relationship between moiré structure and local excitonic emission remains poorly understood because conventional optical spectroscopy averages over many moiré unit cells. Here, we investigate localized excitonic emission in a molybdenum diselenide (MoSe$_2$)/tungsten diselenide (WSe$_2$) heterostructure using scanning tunneling microscope-induced electroluminescence (STM-EL), combining atomic-scale structural characterization with spatially resolved photon spectroscopy. We observe a pronounced contrast between structurally ordered and distorted regions: despite a well-resolved moiré superlattice, flat regions exhibit no detectable emission, whereas nanoscale protrusions (nanobubbles) show distinct excitonic emission features with spatially varying energies and intensities.
Tight-binding calculations suggest that structural distortions can enhance excitonic emission by relaxing momentum constraints on the coupling between interlayer excitons and the STM tip near field.
These findings highlight the importance of local structural distortions in governing excitonic emission in moiré heterostructures and establish STM-EL as a powerful approach for investigating excitonic phenomena with nanoscale spatial resolution.
\end{abstract}

\date{\today}

\maketitle 
\thispagestyle{fancy}
\clearpage
\section*{Introduction}
In twisted transition-metal dichalcogenide (TMDC) bilayers, the resulting moiré superlattice creates a spatially varying potential landscape that can reshape interlayer electronic coupling and modify exciton energies, wavefunctions and localization~\cite{alexeev2019resonantly,seyler2019signatures,tran2019evidence,jin2019observation,yu2017moire,wu2017topological,wu2018theory,naik2018ultraflatbands}. These effects provide a route to engineering excitonic states at the nanometre scale, with implications for quantum light emission, exciton-based devices and the exploration of correlated and topological phenomena~\cite{baek2020highly,qian2024lasing,wang2024quantum,regan2020mott,xiong2023correlated}. Despite substantial progress in optical studies of moiré excitons, determining the real-space distribution of individual excitonic resonances within a moiré supercell remains challenging~\cite{westenberg2026real,li2024imaging,susarla2022hyperspectral,andersen2021excitons,karni2022structure}. Conventional far-field spectroscopy provides valuable information about exciton energies but generally lacks the spatial resolution required to distinguish their localization at different moiré sites. Meanwhile, real-space characterization of excitonic states with simultaneous spatial and spectral resolution remains technically demanding. A direct link between local excitonic emission and the underlying moiré landscape is therefore needed to clarify how the superlattice governs exciton localization and optical response.

Scanning tunneling microscope-induced electroluminescence (STM-EL) has been widely used to investigate optically excited states in single molecules~\cite{chen2010viewing,imada2016real,zhang2016visualizing,qiu2003vibrationally} and to probe excitonic emission and defect-related localized states in TMDC monolayers~\cite{lopez2023tip,geng2024imaging,Huberich2026atomically}. However, its application to spatially resolving excitonic emission in moiré heterostructures remains largely unexplored. Here, we employ low-temperature STM-EL to investigate excitonic emission in a twisted TMDC heterobilayer. By combining the spatial precision of scanning probe microscopy with energy-resolved photon detection, we examine the spatial distribution and spectral characteristics of localized excitonic emission across distinct structural regions of the heterostructure, beyond the spatial averaging inherent to conventional far-field spectroscopy. We show that this phenomenology is captured by tight-binding calculations of the excitons of the heterobilayer, which rationalize the contrast between ordered and distorted regions in terms of a momentum-dependent coupling between interlayer excitons and the STM tip near field.

\section*{Results and Discussion}

\begin{figure}[htbp]
    \centering
    \includegraphics[width=\textwidth]{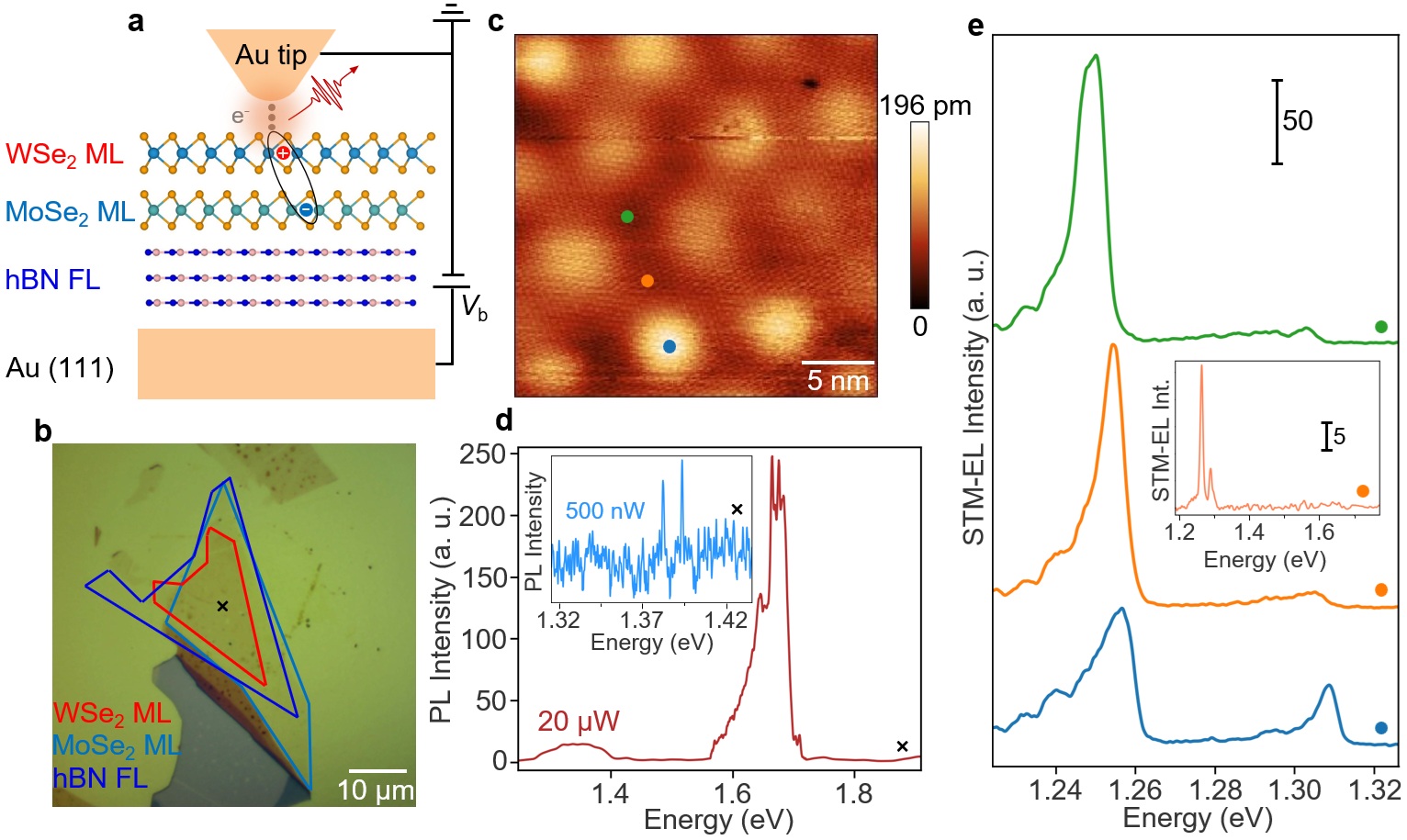}
    \caption{STM electroluminescence (STM-EL) measurements of a twisted MoSe$_2$ and WSe$_2$ heterostructure. a. Schematic of the experimental configuration for STM-EL measurements. The MoSe$_2$/WSe$_2$ heterostructure is placed on a few-layer hBN spacer (3–4 layers) supported by an Au(111) substrate. A sample–tip bias voltage, $V_{\mathrm{b}}$, is applied between the heterostructure and the STM tip to induce a tunneling current. b. Optical microscopy image of the sample, showing the WSe$_2$ monolayer in red, the MoSe$_2$ monolayer in light blue, and the few-layer hBN in blue, with the underlying Au(111) substrate forming the background. c. Atomically resolved constant-current STM topography image of the heterostructure ($V_{\mathrm{b}} = 1~\mathrm{V}$, $I = 10~\mathrm{pA}$). d. Far-field photoluminescence (PL) spectra acquired under continuous-wave laser excitation at 633 nm from the cross-marked region in b. The inset shows a high-resolution PL spectrum acquired from the same region at a lower excitation power of 500 nW. e. STM-EL spectra acquired from the dotted regions in c ($V_{\mathrm{b}} = -2.5~\mathrm{V}$, $I = 100~\mathrm{pA}$). The inset shows the STM-EL spectrum of the orange dot acquired with a grating of 150 grooves per mm ($V_{\mathrm{b}} = -2.5~\mathrm{V}$, $I = 50~\mathrm{pA}$).}
    \label{fig:fig1}
\end{figure}

A near-4°-twisted molybdenum diselenide (MoSe$_2$)/tungsten diselenide (WSe$_2$) heterobilayer was fabricated on a spacer of 3–4 layers of hexagonal boron nitride (hBN) supported by a Au(111) thin film by using a dry transfer~\cite{kim2016van} (Methods). The hBN was introduced to mitigate exciton quenching by the underlying metallic substrate. Prior to transfer into the STM system, the sample was cleaned using atomic force microscopy (AFM) to obtain an ultraclean and flat surface~\cite{rosenberger2018nano}. Fig.~\ref{fig:fig1}a illustrates the schematic of the heterostructure and the STM-EL setup. All measurements were performed at a sample temperature of 9 K. An \textit{in situ} far-field optical setup was integrated with the STM-EL system, enabling complementary far-field photoluminescence (PL) and STM-EL measurements (Fig.~\ref{SI-fig:fig_s1}). The far-field PL spectrum acquired from the marked region in the optical microscopy image of the device (Fig.~\ref{fig:fig1}b) exhibits emission from the intralayer excitons of MoSe$_2$ and WSe$_2$, together with lower-energy emission in the 1.3–1.4 eV range attributed to interlayer excitonic states~\cite{rivera2015observation} (Fig.~\ref{fig:fig1}d). At a reduced excitation power of 500 nW, a series of sharp emission peaks emerges (Fig.~\ref{fig:fig1}d inset), with linewidths as low as $\sim$1 meV, consistent with previously reported moiré excitons in MoSe$_2$/WSe$_2$ heterostructures~\cite{seyler2019signatures}.

The STM topography of the heterobilayer (Fig.~\ref{fig:fig1}c) reveals a moiré-modulated surface, although the image does not by itself establish the local moiré periodicity, as discussed below. STM-EL spectra acquired at three positions within the imaged region (Fig.~\ref{fig:fig1}e) exhibit narrow emission peaks in the 1.2–1.32 eV range, overlapping with the lower-energy peaks observed by the far-field PL. Notably, no obvious intralayer-exciton emission is observed in the STM-EL spectra (Fig.~\ref{fig:fig1}e inset), consistent with the different carrier-injection and recombination pathways involved in electrical excitation~\cite{binder2019upconverted}. Although the STM-EL features are relatively narrow, their representative linewidths of approximately 8 meV are substantially broader than those of the sharp far-field PL peaks. This difference may reflect the distinct electrical and optical excitation pathways, as well as local variations in the excitonic environment and the electromagnetic properties of the STM tip–sample junction~\cite{lopez2023tip,pommier2019scanning}. Possible contributions include tip-induced electric fields, spatial variations in the local potential, and modifications to radiative or nonradiative decay pathways~\cite{roslawska2022mapping}.

\begin{figure}[htbp]
    \centering
    \includegraphics[width=\textwidth]{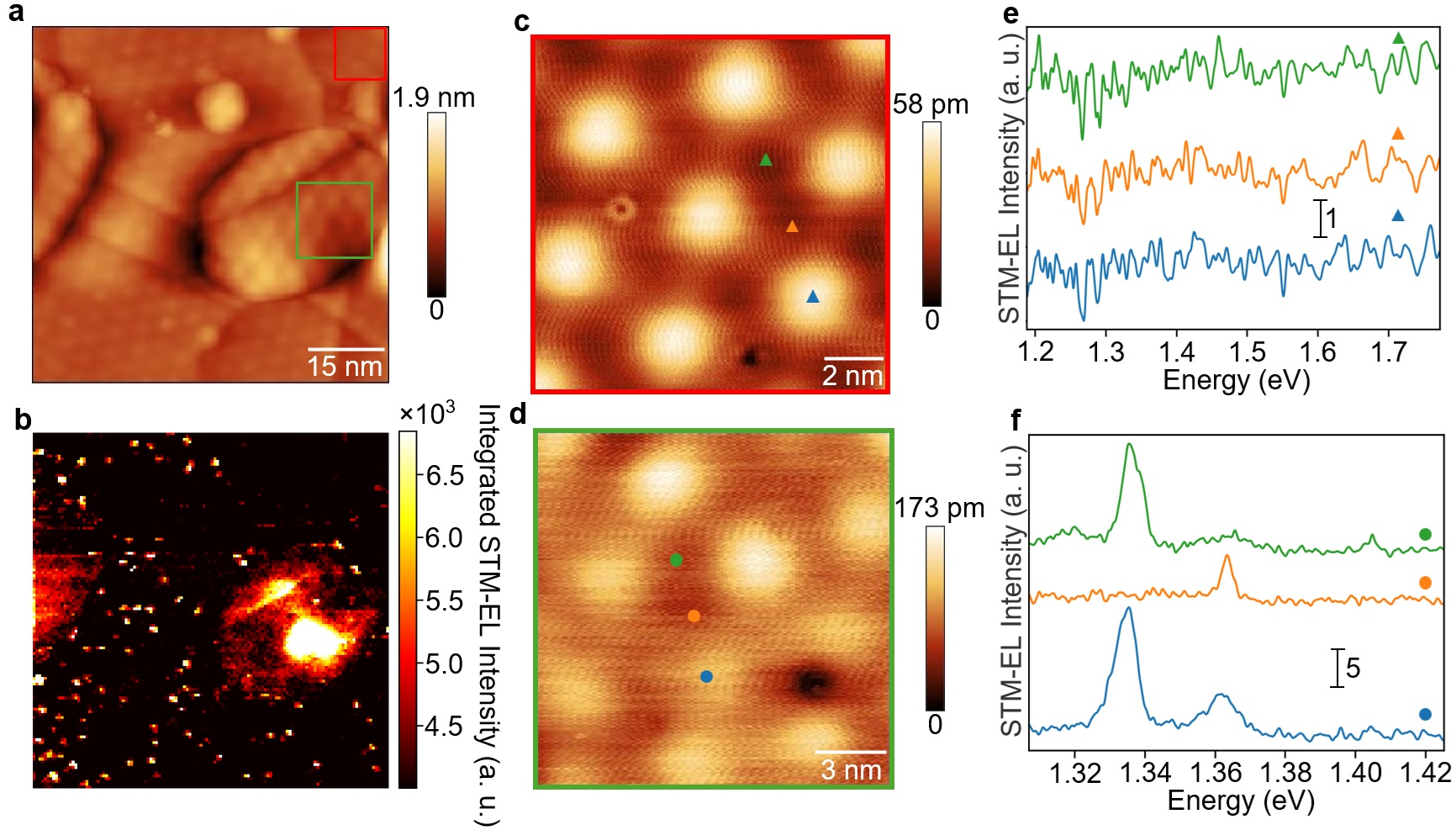} % the group's Figures/fig2.jpeg with e, f redrawn
    \caption{Spatial and luminescence mapping. a. STM topography image of the MoSe$_2$/WSe$_2$ heterostructure ($V_{\mathrm{b}} = 1~\mathrm{V}$, $I = 10~\mathrm{pA}$). b. APD photon-intensity map of the same area acquired in constant-current mode ($V_{\mathrm{b}} = -2~\mathrm{V}$, $I = 100~\mathrm{pA}$, a pixel acquisition time of 300 ms). c. and d. Sub-nanoscale resolution constant-current STM topography images acquired from the red-square and green-square regions in a, respectively ($V_{\mathrm{b}} = 1~\mathrm{V}$, $I = 10~\mathrm{pA}$). e. and f. STM-EL spectra acquired at the marked positions in c and d, respectively ($V_{\mathrm{b}} = -2.5~\mathrm{V}$,  $I = 1~\mathrm{nA}$), with triangular and circular markers indicating the measurement positions in c and d, respectively.}
    \label{fig:fig2}
\end{figure}

To investigate the relationship between surface morphology and excitonic emission in the MoSe$_2$/WSe$_2$ heterostructure, we combined STM topography with nanoscale-resolved STM-EL measurements. The STM topography image (Fig.~\ref{fig:fig2}a) reveals a heterogeneous surface comprising relatively flat regions (red square) and prominent nanoscale protrusions (green square). These protrusions, hereafter referred to as nanobubbles, have typical heights of approximately 1 nm and may originate from local interfacial decoupling within the heterostructure, either between the MoSe$_2$ and WSe$_2$ monolayers or between the TMDC layers and the underlying hBN spacer. Such local separation may result from residual organic adsorbates or trapped vacuum pockets at these interfaces~\cite{purdie2018cleaning,khestanova2016universal}. The corresponding avalanche photodiode (APD) photon map (Fig.~\ref{fig:fig2}b) exhibits a highly non-uniform spatial distribution of detected emission, with bright regions associated with nanobubbles and minimal signal from flat areas. This contrast suggests that the detectable STM-EL response varies substantially with local position and may be associated with structural variations across the heterostructure.

High-resolution STM topography measurements reveal distinct structural characteristics in the flat and non-flat regions (Fig.~\ref{fig:fig2}c,d, respectively). The flat region (Fig.~\ref{fig:fig2}c) exhibits a well-resolved moiré superlattice with a period of $\sim$4.3 nm, consistent with the expected length scale of the near-4°-twisted MoSe$_2$/WSe$_2$ heterostructure (Fig.~\ref{SI-fig:fig_s3}). In contrast, the non-flat region (Fig.~\ref{fig:fig2}d) exhibits pronounced topographic distortions, with moiré-like modulations that are less clearly periodic, preventing a reliable determination of the local moiré period. The corresponding STM-EL spectra further reveal a striking difference between these regions. Spectra acquired at three positions within the flat region (Fig.~\ref{fig:fig2}e) show no pronounced emission peaks over the measured energy range of approximately 1.2–1.8 eV. Notably, no discernible moiré-related emission emerges even under substantially higher excitation conditions, with a sample bias of $V_{\mathrm{b}} = 6~\mathrm{V}$ and a tunneling current of $I = 6~\mathrm{nA}$ or $V_{\mathrm{b}} = -6~\mathrm{V}$ and $I = 6~\mathrm{nA}$ (Fig.~\ref{SI-fig:fig_s4}a). Conversely, spectra acquired at selected positions within the non-flat region (Fig.~\ref{fig:fig2}f) reveal distinct emission features between 1.32 and 1.42 eV, with representative FWHM values of $\sim$5 meV.

The absence of pronounced STM-EL peaks in the flat region, despite its well-resolved moiré superlattice, indicates that moiré structural order alone is insufficient to ensure detectable excitonic emission under electrical excitation. Several factors may contribute to the observed spatial contrast. First, nonradiative energy transfer to the underlying Au substrate may quench excitonic emission in the flat regions, whereas the increased separation from the substrate at nanobubbles may weaken this coupling~\cite{lorchat2020filtering,hong2014ultrafast}. Second, differences in electrical excitation pathways and local tunnelling channels may influence the population of excitonic states under STM-EL compared with optical excitation in far-field PL~\cite{pommier2019scanning}. Third, local structural variations, including strain, defects and changes in interlayer separation, may modify the electronic structure and excitonic potential landscape, contributing to spatial variations in emission characteristics~\cite{ge2024unraveling,shabani2022ultralocalized}. Fourth, the plasmonic nanocavity formed between the STM tip and the sample may modify the local optical density of states and influence radiative emission efficiency~\cite{lopez2023tip}. These mechanisms may act concurrently, although their individual contributions cannot be fully separated by the present measurements.

To further investigate the origin of the contrasting emission responses, we use a
multiorbital tight-binding model for the heterostructure including interactions and
excitonic effects, to capture the momentum-dependent coupling between interlayer excitons and the STM tip near field (Methods and Supplementary Section~\ref{SI-sec:model}). We choose the twist angle of our model to match the moiré period $L_{\mathrm M}$ measured in the flat region, and we represent the nanobubbles by structural distortions and a larger interlayer separation. In the flat region, the twist displaces the \(\mathbf{K}\) valleys of the two layers by \(\Delta K=4\pi/3L_{\mathrm M}\), leading to a momentum mismatch for the transition current of the lowest interlayer exciton. Since the near field of the tip is spatially extended, it has little Fourier weight at this momentum. As a result, the coupling of the near field to the exciton is strongly suppressed. Although thermally populated exciton states at higher energy can contribute to the emission, the calculated intensity remains below the experimental noise level, even without quenching by the substrate. In contrast, the structural distortions of the nanobubbles move part of the weight of the transition current to small wavevectors, leading to a stronger coupling to the tip near field. The calculated spectra reproduce the observed contrast between the weak emission in flat regions and enhanced emission in nanobubbles, suggesting that momentum-dependent optical coupling provides a possible explanation for the spatially selective STM-EL response (Fig.~\ref{SI-fig:th_el}, Supplementary Section~\ref{SI-sec:dark}).

The calculations also provide a possible interpretation of the two emission lines observed in the nanobubbles. The lower-energy feature is assigned to spin-conserving recombination of the lowest interlayer exciton, $X_0$, and the higher-energy feature to spin-flip recombination of its spin partner, $X_0^\mathrm{T}$. Spin–orbit coupling enables interlayer hopping with a spin flip, making \(X_0^\mathrm{T}\) optically active~\cite{yu2018brightened}. With the line strengths fitted to Fig.~\ref{fig:fig2}f, our model reproduces the spatially varying relative intensities of the two lines, which stem from their distinct recombination mechanisms. The calculated splitting, in contrast, is smaller than the measured one. This assignment requires \(X_0^\mathrm{T}\) to recombine before relaxing to \(X_0\) and should therefore be regarded as a possible interpretation of the observed spectral features (Supplementary Section~\ref{SI-sec:lines}).

\begin{figure}[htbp]
    \centering
    \includegraphics[width=\textwidth]{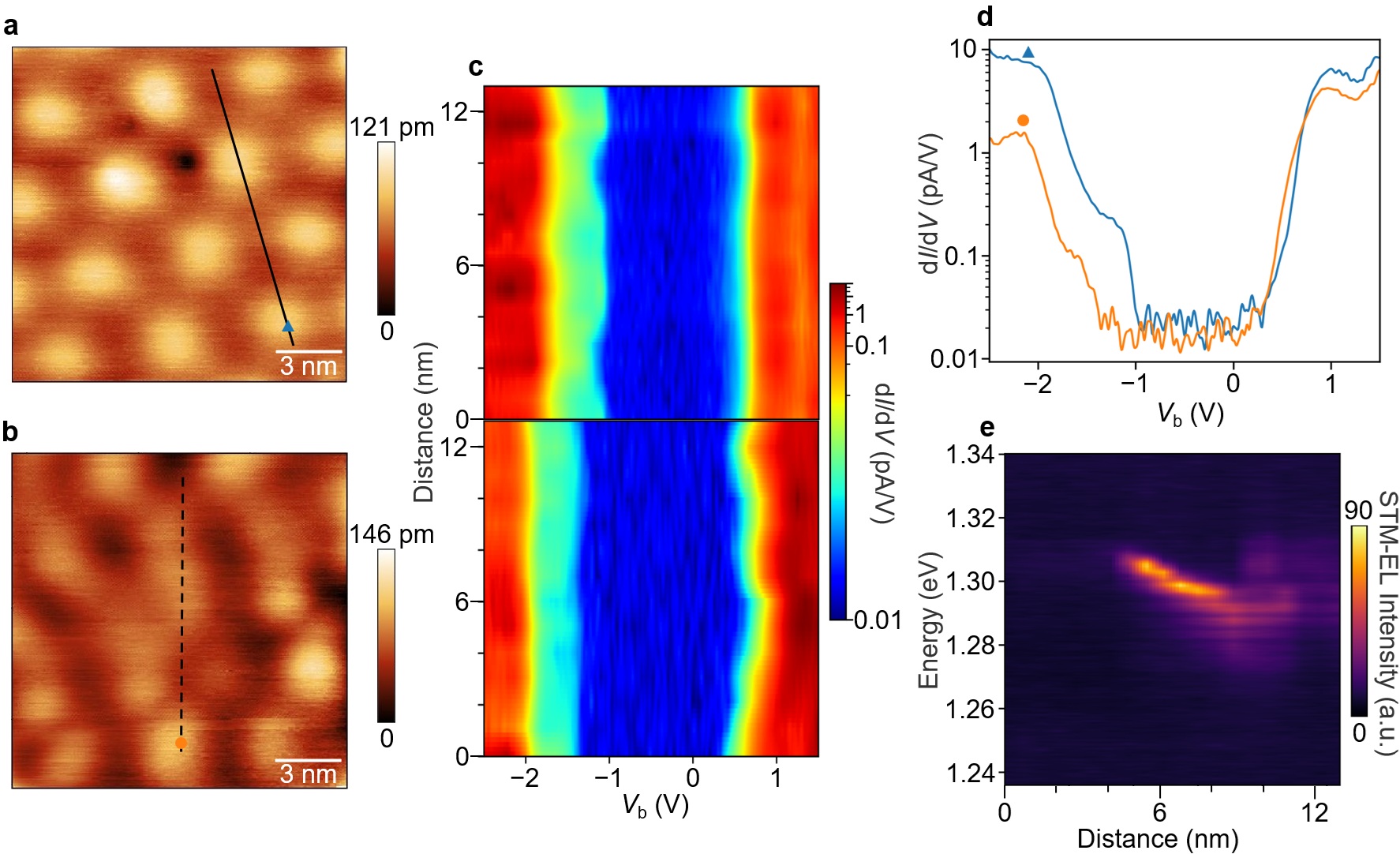} % the group's Figures/fig3.jpeg with d redrawn
    \caption{Correlation between surface topography, electronic structure, and electroluminescence. a.,b. STM topography images of relatively flat and non-flat regions of the MoSe$_2$/WSe$_2$ surface, respectively ($V_{\mathrm{b}} = 1~\mathrm{V}$, $I = 10~\mathrm{pA}$). The black solid line in a and the black dashed line in b indicate the paths along which the scanning tunneling spectroscopy (STS) line profiles were acquired. The blue triangle in a and the orange dot in b mark the specific locations from which the representative STS spectra in d were extracted. c. STS line profiles ($I = 100~\mathrm{pA}$) along the solid line in a and the dashed line in b. d. Representative differential conductance (d$I$/d$V$) spectra extracted at the locations marked by the blue triangle in a and the orange dot in b. e. STM-EL spectra recorded along the dashed line in b ($V_{\mathrm{b}} = -2.5~\mathrm{V}$, $I = 2~\mathrm{nA}$).}
    \label{fig:fig3}
\end{figure}

To investigate the relationship between surface morphology and local electronic structure in the MoSe$_2$/WSe$_2$ heterostructure, we performed spatially resolved scanning tunneling spectroscopy (STS) along representative line profiles across relatively flat and non-flat regions (Fig.~\ref{fig:fig3}a,b). The corresponding STS maps (Fig.~\ref{fig:fig3}c) reveal a clear difference in the local electronic structure between the two regions. In particular, the negative-bias conductance onset, associated with the valence-band maximum (VBM), shifts towards more negative bias in the non-flat region, whereas the positive-bias onset, associated with the conduction-band minimum (CBM), remains comparatively unchanged. This difference is also evident in the representative differential conductance ($\mathrm{d}I/\mathrm{d}V$) spectra (Fig.~\ref{fig:fig3}d). The band edges can be estimated following refs.~\cite{ugeda2014giant,lopez2023tip}. The VBM shifts from approximately $-1 \pm 0.02~\mathrm{V}$ in the flat region to $-1.38 \pm 0.02~\mathrm{V}$ in the non-flat region, corresponding to a shift of $0.38 \pm 0.04~\mathrm{eV}$. By comparison, the CBM onset changes only slightly, from $0.31 \pm 0.02~\mathrm{V}$ to $0.29 \pm 0.02~\mathrm{V}$. These values yield apparent electronic bandgaps of $E_{\mathrm{g}}=1.31 \pm 0.04~\mathrm{eV}$ and $1.67 \pm 0.04~\mathrm{eV}$ for the flat and non-flat regions, respectively. The electronic structure of the flat region is broadly consistent with the reported band alignment of R-type MoSe$_2$/WSe$_2$ heterostructures~\cite{gillen2018interlayer,torun2018interlayer,nieken2022direct}. These results indicate that the local structural variations are accompanied by a pronounced modification of the occupied electronic states, while the unoccupied-state onset is comparatively less affected.

Our calculations trace this asymmetry to the electronic states that determine the \(\mathrm{d}I/\mathrm{d}V\) onsets (Methods). The \(\mathbf{K}\)-valley valence-band edge, where the interlayer exciton forms, has approximately three orders of magnitude less weight at the tip than the highest valence-band state at \(\boldsymbol{\Gamma}\) (Fig.~\ref{SI-fig:th_bands}a), due to its large in-plane momentum~\cite{zhang2015probing} and in-plane \(d\)-orbital character. Consequently, the valence-band onset is dominated by the \(\boldsymbol{\Gamma}\) state, whereas in our model the conduction-band onset is determined by the $\mathbf{Q}$ valley, slightly above the $\mathbf{K}$-valley minimum. Unlike the \(\mathbf{K}\)-valley band edges, which are predominantly layer-localized, the \(\boldsymbol{\Gamma}\) state is shared by both layers and shifts upwards through interlayer coupling. Increasing the interlayer separation in the nanobubble weakens this coupling, lowering the \(\boldsymbol{\Gamma}\) state and shifting the calculated valence-band onset towards more negative bias, while leaving the \(\mathbf{K}\)-valley band edges largely unchanged (Fig.~\ref{SI-fig:th_bands}). Our model reproduces the measured shift of the valence-band onset, read at 1--2\,\% of the maximum intensity, whereas the larger shift quoted above also includes a weak shoulder that is absent in our model (Supplementary Section~\ref{SI-sec:didv}). Thus, the change in the apparent tunnelling gap primarily reflects the shift of the \(\boldsymbol{\Gamma}\) state, whereas the \(\mathbf{K}\)-valley states barely move. This explains why the interlayer-exciton transition energy remains nearly unchanged.

To further investigate the spatial dependence of the electroluminescence response, we acquired STM-EL spectra at multiple positions along the dashed line in Fig.~\ref{fig:fig3}b. The resulting intensity map (Fig.~\ref{fig:fig3}e) reveals a continuously redshifting emission feature, from approximately 1.31 to 1.29 eV over several nanometres, indicating a spatial variation in the local excitonic transition energy. The individual spectra (Fig.~\ref{SI-fig:fig_s5}) are more consistent with a continuously shifting emission line than with a few fixed-energy emitters, although contributions from closely spaced states cannot be excluded (Supplementary Section~\ref{SI-sec:shift_edges}). Notably, the conduction-band onset shifts by an order of magnitude more than the emission energy along the same scan (Fig.~\ref{fig:fig3}c, e), suggesting that isotropic strain alone cannot account for the observed redshift. Spatial variations in strain, interlayer separation and dielectric screening, together with electrostatic band shifts and a possible tip-induced Stark effect, may contribute to this behaviour (Fig.~\ref{SI-fig:fig_s6}b). Although the moiré potential may also influence the local exciton energy, the present measurements do not establish a direct relationship between the redshift and the moiré periodicity or identify its microscopic origin.

The spatial variation in emission energy and spectral features observed across different measurement positions is consistent with the structural and electronic inhomogeneity of the heterostructure. In particular, local variations in strain, stacking configuration and interlayer separation can modify the electronic band structure and exciton binding energy, resulting in spatially dependent interlayer exciton transition energies. Consequently, although the underlying emission mechanism may remain the same, the energies of the emitted photons and the number of resolvable emission peaks can differ between locations. Indeed, spatially dependent emission energies and variations in the number of excitonic peaks, including single and multiple emission features, have also been reported in previous far-field PL studies~\cite{seyler2019signatures,baek2020highly}. Consistent with this behaviour, additional STM-EL spectra acquired from different nanobubbles (Fig.~\ref{SI-fig:fig_s6}) reveal multiple emission peaks around 1.4 eV. These observations suggest that the local structural environment plays an important role in determining the energy and spectral characteristics of the emitting excitonic states, without necessarily implying a change in the underlying exciton formation and recombination mechanism.

\begin{figure}[htbp]
    \centering
    \includegraphics[width=\textwidth]{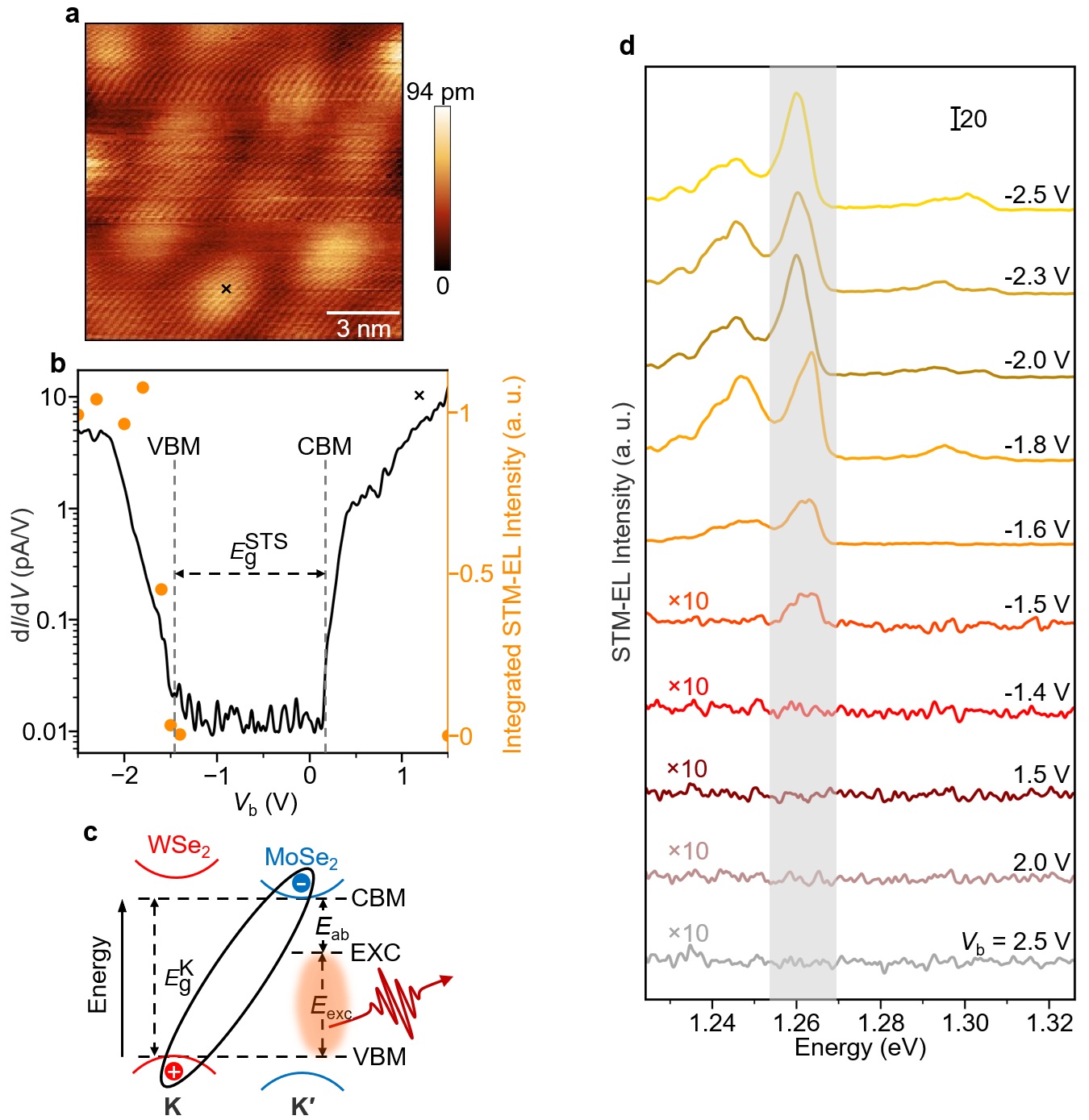}
    \caption{Bias-dependent electronic spectroscopy and STM-EL. a. STM topography image of the MoSe$_2$/WSe$_2$ surface ($V_{\mathrm{b}} = 1~\mathrm{V}$, $I = 10~\mathrm{pA}$). b. Differential conductance (d$I$/d$V$) spectrum acquired from the cross-marked region in a, overlaid with the bias-dependent integrated STM-EL intensity (orange dot) of the spectral peak (shaded area) shown in d ($I = 100~\mathrm{pA}$). c. Proposed  STM-EL mechanism. Under electrical excitation, an electron occupies the MoSe$_2$ conduction-band minimum (CBM), while a hole occupies the WSe$_2$ valence-band maximum (VBM), forming an interlayer exciton. The energy separation between the CBM and VBM defines the apparent electronic bandgap $E_{\mathrm{g}}^{\mathrm{STS}}$. The apparent interlayer exciton binding energy $E_{\mathrm{ab}}$ places the exciton state (EXC) below the electron–hole transition energy, resulting in the optical transition energy ($E_{\mathrm{exc}}$). Radiative recombination of the interlayer exciton produces electroluminescence, which is enhanced by the Purcell effect within the tip–sample plasmonic cavity (orange halo). d. STM-EL spectra recorded at different sample biases under constant-current conditions of $I = 100~\mathrm{pA}$.}
    \label{fig:fig4}
\end{figure}

To gain further insight into the mechanism underlying STM-EL in the MoSe$_2$/WSe$_2$ heterostructure, we investigated the relationship between its local electronic structure and bias-dependent optical response. Fig.~\ref{fig:fig4}b shows the d$I$/d$V$ spectrum acquired at the measurement position indicated in Fig.~\ref{fig:fig4}a, together with the integrated STM-EL intensity as a function of sample bias. The STS spectrum reveals two distinct conductance onsets, corresponding to the CBM at $0.16 \pm 0.02~\mathrm{V}$ and the VBM at $-1.54 \pm 0.02~\mathrm{V}$, following the procedure described in refs.~\cite{ugeda2014giant,lopez2023tip}. These values yield a single-particle electronic bandgap of $E_{\mathrm{g}}^{\mathrm{STS}} = E_{\mathrm{CBM}} - E_{\mathrm{VBM}} = 1.7 \pm 0.03~\mathrm{eV}$. The relative position of the Fermi level ($V_{\mathrm{b}} = 0~\mathrm{V}$) with respect to the band edges reveals n-type doping for our samples, although with a very low carrier concentration. From Fig.~\ref{fig:fig4}d, the interlayer exciton emission energy is estimated to be $E_{\mathrm{exc}} = 1.26~\mathrm{eV}$, leading to an apparent exciton binding energy, $E_{\mathrm{ab}} = E_{\mathrm{g}}^{\mathrm{STS}}-E_\mathrm{exc}$, of $440 \pm 30~\mathrm{meV}$. This value is consistent with the lower bound of about 0.2~eV that angle-resolved photoemission spectroscopy (ARPES) and photoluminescence give for the interlayer exciton~\cite{wilson2017determination}, and it is roughly four times the binding energy of about 0.1~eV that we calculate (Methods). The large apparent value reflects the states that determine the STS onsets. As discussed above, the $\mathbf{K}$-valley valence-band edge, where the interlayer exciton forms, has about three orders of magnitude less weight at the tip than the $\boldsymbol{\Gamma}$ state (Fig.~\ref{SI-fig:th_bands}a). The valence-band onset is therefore determined by $\boldsymbol{\Gamma}$ and the conduction-band onset by the $\mathbf{Q}$ valley. As a result, the STS gap is larger than the gap at $\mathbf{K}$, and $E_{\mathrm{ab}}$ overestimates the binding energy~\cite{zhang2015probing}.

Fig.~\ref{fig:fig4}d shows the emergence of emission peaks at a sample bias of $V_{\mathrm b}=-1.5$ V. This onset approximately coincides with the negative-bias conductance onset associated with the VBM (Fig.~\ref{fig:fig4}b), suggesting that tunnelling involving the occupied electronic states plays an important role in initiating the electroluminescence. Notably, no corresponding low-energy emission was detected under positive-bias excitation, even at $V_{\mathrm{b}}=6~\mathrm{V}$ and $I=6~\mathrm{nA}$ (Fig.~\ref{SI-fig:fig_s4}). Based on the type-II band alignment of the MoSe$_2$/WSe$_2$ heterostructure (Fig.~\ref{fig:fig4}c), we propose that the emission originates from interlayer excitons formed by electrons and holes residing predominantly in the MoSe$_2$ and WSe$_2$ layers, respectively. In this configuration, the valence-band edge is predominantly associated with WSe$_2$, whereas the conduction-band edge is predominantly associated with MoSe$_2$. Under negative sample bias, electrons tunnel from the occupied WSe$_2$-derived states towards the STM tip, leaving holes in the WSe$_2$ monolayer. Meanwhile, the electrically connected Au(111) substrate can act as an electron reservoir, potentially supplying electrons to the MoSe$_2$-derived conduction states through the hBN spacer (Fig.~\ref{fig:fig1}a). When the sample bias magnitude exceeds the energy threshold for accessing the occupied states and populating the excitonic state, the spatially separated electrons and holes can form interlayer excitons through their Coulomb attraction. The resulting exciton binding energy represents the energy required to dissociate the bound electron–hole pair. These excitons can subsequently relax and recombine radiatively, with their emission potentially enhanced by the electromagnetic field confined within the tip–sample junction.

The different electronic structures of the flat and non-flat regions provide further insight into their contrasting electroluminescence responses. As shown in Fig.~\ref{fig:fig3}d, the flat region exhibits an apparent electronic bandgap approximately 400 meV smaller than that of the non-flat region. However, as discussed above, our tight-binding calculations indicate that the apparent band edges measured by STS are dominated by electronic states near the $\boldsymbol{\Gamma}$ and $\mathbf{Q}$ points, whereas the interlayer excitons form from electronic states near the $\mathbf{K}$ valleys. Therefore, the difference in the apparent tunnelling gaps does not necessarily translate into a comparable difference in exciton energies. The calculations further show that the interlayer exciton in the flat region is located only slightly below that in the nanobubble and has a similar binding energy. As a result, we do not attribute its absence from the measured STM-EL spectra to an emission energy below the sensitivity range of the detector. In our model, the twist-induced momentum mismatch between the $\mathbf{K}$ valleys of the two layers suppresses the coupling of the lowest interlayer exciton to the STM tip near field, whereas structural distortions in the nanobubbles relax this momentum constraint and enable detectable emission. This mechanism may act together with the other factors discussed above, such as the quenching of the emission by the Au substrate.

In conclusion, we have demonstrated the use of STM-EL to investigate localized excitonic emission in a near-4°-twisted MoSe$_2$/WSe$_2$ heterostructure with nanoscale spatial resolution. Despite the well-resolved moiré superlattice in the flat regions, detectable emission is predominantly observed at structurally distorted nanobubbles, with spatially varying emission energies and spectral features. Our tight-binding calculations support momentum-dependent optical coupling as an origin of this contrast, since the twist-induced momentum mismatch suppresses coupling of the lowest interlayer exciton to the STM tip near field in ordered regions, whereas structural distortions relax this constraint and enable emission. The calculations further indicate that the apparent band edges measured by STS are dominated by electronic states away from the $\mathbf{K}$ valleys, which can account for the large apparent exciton binding energy. These findings highlight the importance of momentum selection and local structural distortions in governing excitonic emission in moiré heterostructures. Future studies combining controlled structural modifications, improved plasmonic coupling and atomic-resolution characterization could further clarify the relationship between moiré potentials, local structural inhomogeneities and excitonic emission.

\bibliographystyle{apsrev4-1}
\bibliography{excitonic,theory}

\clearpage
%\begingroup
%\makeatletter
%\renewcommand{\@biblabel}[1]{[#1]}
%\makeatother
%\bibliographystyle{apsrev4-1}
%\bibliography{excitonic,theory}
%\endgroup

%\clearpage

\clearpage
\clearpage
\clearpage
\clearpage
\clearpage

\section*{Methods}
\subsection*{Sample preparation} 
The MoSe$_2$/WSe$_2$ heterostructure was fabricated using a micromechanical stacking technique. Monolayer MoSe$_2$, monolayer WSe$_2$, and few-layer hBN flakes ($\sim$1 nm) were mechanically exfoliated onto Si substrates coated with 300 nm thermal SiO$_2$, except for hBN, which was exfoliated onto substrates with 90 nm thermal SiO$_2$ to optimize optical contrast. The TMDC monolayers were identified by optical contrast and PL microscopy, whereas the thicknesses of the hBN flakes were determined by optical contrast and subsequently verified by AFM. The heterostructure was assembled using a poly(vinyl alcohol) (PVA) stamp on a polydimethylsiloxane (PDMS) dome by sequentially stacking monolayer WSe$_2$, monolayer MoSe$_2$, and few-layer hBN. The assembled stack and the PVA stamp were then transferred onto a commercial Au(111) thin film grown on a mica substrate (Phasis). Residual PVA was removed by immersing the substrate in a warm deionized water bath for several hours, followed by rinsing with high-purity acetone and isopropanol. Post-transfer AFM cleaning was performed to obtain an ultraclean and bubble-free heterostructure surface. Finally, the sample was annealed at 250 °C for 12 hours under ultrahigh vacuum to reduce surface contamination before STM measurements.

\subsection*{STM measurements}
All experiments were performed using a commercial STM (Unisoku-1400) operating at a sample temperature of 9 K under ultrahigh vacuum conditions ($p < 3 \times 10^{-10}$ mbar). An optical access system incorporating two bi-convex aspheric lenses (NA = 0.45) was integrated with the STM to enable \textit{in situ} optical excitation and detection of photon emission from the sample. A continuous-wave laser operating at 633 nm (Coherent OBIS LX SF) was used for $\mu$PL measurements. Photons emitted during either $\mu$PL or STM-EL measurements were collected and coupled into a multimode optical fibre, which directed the signal to either a monochromator (Andor Shamrock 500i), equipped with a thermoelectrically cooled charge-coupled device camera (Andor Newton 920), for spectral analysis, or an APD (Excelitas SPCM-AQRH-10) for photon detection. All STM-EL spectra were acquired with an integration time of 90 s, unless otherwise specified. The APD output was connected to a time-tagger (PicoQuant MultiHarp 150) for photon counting.

Gold tips were prepared by conditioning them on a clean Au(111) surface. The tip-induced plasmonic response was optimized to achieve strong cavity coupling, with the plasmon resonance spectrally overlapping the MoSe$_2$/WSe$_2$ interlayer emission (Fig.~\ref{SI-fig:fig_s2}). STM topography was acquired in constant-current mode, with the bias voltage applied to the sample. STS data were collected using a lock-in amplifier (Nanonis Specs) operating at a bias modulation of 30 mV and a resonance frequency at 403 Hz.

\subsection*{Theoretical model}
We model the heterobilayer with the spinful atomistic multiorbital tight-binding Hamiltonian $H=H_{\mathrm{MoSe_2}}+H_{\mathrm{WSe_2}}+H_\mathrm{SOC}+H_\perp+H_\mathrm R$ (Supplementary Section~\ref{SI-sec:model}). Here, $H_{\mathrm{MoSe_2}}$ and $H_{\mathrm{WSe_2}}$ are the three-band models~\cite{liu2013three} for the metal $d_{z^2}$, $d_{xy}$ and $d_{x^2-y^2}$ orbitals, aligned with the valence-band offset measured by photoemission~\cite{wilson2017determination}, and $H_\mathrm{SOC}$ is the spin--orbit coupling of each layer, with an onsite term that splits the valence band and a hopping between next-nearest-neighbor $d_{z^2}$ orbitals that splits the conduction band at $\mathbf{K}$~\cite{liu2013three}. The interlayer coupling $H_\perp$ has a two-center part~\cite{slater1954simplified}, which varies with the local stacking, and a correction that captures the position of the valence states at $\boldsymbol{\Gamma}$ measured by photoemission~\cite{wilson2017determination}. $H_\mathrm R$ is a Rashba-type interlayer hopping that flips the spin. A twist of $4.41^\circ$ from the R-type stacking yields the measured moiré period $L_\mathrm M$. For the nanobubbles, we move the layers 0.5~\AA\ further apart and displace the W atoms by a smooth random field with wavelengths between 11 and 22~nm. This field changes the local twist angle by $0.5^\circ$ (root mean square) and keeps the average period. We obtain the interlayer excitons from the Bethe--Salpeter equation with the Rytova--Keldysh interaction~\cite{rytova1967screened,keldysh1979coulomb}, and the differential conductance $\mathrm{d}I/\mathrm{d}V$ in the Tersoff--Hamann approximation~\cite{tersoff1985theory} with Chen's derivative rule~\cite{chen1990tunneling}. The STM-EL spectrum follows from the coupling of the near field to the transition current density of the excitons~\cite{pedersen2001optical}. We take the excitons of each of the two spin classes in thermal equilibrium at the sample temperature of 9~K, and we fit the strengths of the two emission lines to Fig.~\ref{fig:fig2}f together with the placement of the measured tip arrangement. The width of the near field, $w=4.5$~nm, is the value that fits Fig.~\ref{fig:fig2}f best while keeping the calculated emission of the flat region below the noise of Fig.~\ref{fig:fig2}e. Since the absolute band energies and the size of the gap are not determined by the three-band model, we shift the bands rigidly, placing the lowest conduction state at $\mathbf{K}$ at the measured conduction onset of each region and setting the gap at $\mathbf{K}$ to the emission energy plus the calculated exciton binding energy of about 0.1~eV.

\subsection*{Use of AI tools}
We used Claude Code (Anthropic), with the Opus 5.5 and Fable 5.2 models, for code debugging, optimization, and proofreading.

\section*{Data availability}
All the data supporting the findings are available from the corresponding authors upon request.

\section*{Acknowledgments}
This research made use of the facilities of the Nanoscience Center 
(NSC) at the University of Jyv\"askyl\"a (JYU) 
and the computational resources provided by the Aalto Science-IT 
project.
This work was supported by the European Research Council 
(ERC-2021-StG No. 101039500, ``Tailoring Quantum Matter on the Flatland'',
ERC Consolidator Grant ULTRATWISTROICS, Grant Agreement 
No. 101170477) and the Research Council of Finland through 
Academy Projects (Nos. 370910 and 370912) and the Finnish 
Quantum Flagship (Project Nos. 359240 and 358877-Aalto University).
We acknowledge the Finnish Centre of Excellence in Quantum Materials 
(QMAT, Project No. 374166).
We also acknowledge financial support from the Jane and Aatos 
Erkko Foundation, InstituteQ, and the Finnish Ministry of Education 
and Culture through the Quantum Doctoral Education Pilot Program 
(QDOC No. VN/3137/2024-OKM-4).

\section*{Contributions}

TNT and SK conceived the experiment. TNT built the optical setup and fabricated the device. TNT and AG carried out the low-temperature $\mu$PL and STM experiments and analyzed the experimental data. KW and TT grew the hBN single crystal. YS and AM developed the theoretical model and performed the calculations under the supervision of JLL. TNT, AG and SK wrote the manuscript with input from all coauthors. All authors contributed to editing and preparing the manuscript.
%\subsection*{Corresponding authors}

%Correspondence to 

%\section*{Ethics declarations}
\section*{Competing interests}
The authors declare no competing interests.
%\section*{Supplementary information}

\end{document}